\documentclass[aps,prapplied,reprint,superscriptaddress,floatfix,longbibliography]{revtex4-1}
\usepackage{graphicx}
\usepackage{bm}
\usepackage{siunitx}
\usepackage{amsmath}
\usepackage{amssymb}
\usepackage{placeins}
\usepackage{xcolor}
\usepackage[hidelinks]{hyperref}
\hypersetup{
bookmarksnumbered=true,
pdftitle={Physics-Informed Learning for Degenerate Inverse Design of Surface Acoustic Wave Resonators},
pdfauthor={Zeji Li, Yu-Yuan Chen, Tie-Fu Li, Yu-xi Liu},
pdfsubject={Design-to-response degeneracy and physics-informed inverse learning of SAW resonators},
pdfkeywords={surface acoustic wave, SAW resonator, inverse design, degeneracy, physics-informed machine learning, neural network, coupling-of-modes}
}

\newcommand{\epsTol}{5\times10^{-3}}         %
\newcommand{\Nidt}{N_{\mathrm{IDT}}}
\newcommand{\Npair}{N_{\mathrm{pair}}}
\newcommand{\Nref}{N_{\mathrm{ref}}}
\newcommand{\thv}{\bm{\theta}}               %
\newcommand{\Yop}{\mathcal{Y}}               %
\newcommand{\Seps}{\mathcal{S}_{\varepsilon,\tau}} %
\newcommand{\etot}{e_{\mathrm{tot}}}

\allowdisplaybreaks[1]
\begin{document}

\title{Physics-Informed Learning for Degenerate Inverse Design\\
of Surface Acoustic Wave Resonators}

\author{Zeji Li}
\affiliation{School of Integrated Circuits, Tsinghua University, Beijing 100084, China}

\author{Yu-Yuan Chen}
\affiliation{School of Integrated Circuits, Tsinghua University, Beijing 100084, China}

\author{Tie-Fu Li}
\email{litf@tsinghua.edu.cn}
\affiliation{School of Integrated Circuits, Tsinghua University, Beijing 100084, China}

\author{Yu-xi Liu}
\email{yuxiliu@mail.tsinghua.edu.cn}
\affiliation{School of Integrated Circuits, Tsinghua University, Beijing 100084, China}

\date{December 7, 2026}

\begin{abstract}
Inverse design of surface acoustic wave resonators seeks layouts that reproduce a target admittance while satisfying geometric constraints.
Geometrically distinct layouts can meet the same specification, so fitting a single generating layout can penalize valid alternatives.
We use the physical origin of this inverse-design degeneracy to guide a multihead neural network.
A half-wavelength shift of the gap between the interdigital transducer (IDT) and a reflector nearly restores the round-trip phase,
and the reflection saturates once a reflector spans several amplitude decay lengths.
Periodic gap supervision retains phase information without selecting a branch.
Reflector labels constrain only short gratings, and the network predicts complete layouts in selected half-wavelength gap intervals.
A coupling-of-modes (COM) model calibrated by finite-element calculations supplies the training responses and verifies, after fabrication projection, the twenty candidate layouts returned in one network evaluation.
On 2000 independent COM targets, mean target success is $96.7\%$, compared with $69.0\%$ for a mixture-density network and $36.7\%$ for gradient-boosted phase regression with half-wavelength enumeration.
The multihead network finds valid designs on at least two gap branches for $93.8\%$ of the targets.
The success advantage is largest for short IDTs, and absolute gap labels lose about a quarter of the solved targets.
The predicted alternatives include shorter saturated reflectors and allow a given resonator to be redesigned for fewer electrodes or smaller active area at the same spectral tolerance.
\end{abstract}
\maketitle

\section{Introduction}
\label{sec:intro}

Surface acoustic wave (SAW) devices have extensive applications in classical and quantum systems.
They typically use interdigital transducers (IDTs) patterned on a piezoelectric substrate to excite and detect surface-confined elastic waves.
Radio-frequency resonators and filters require control of resonant frequency, bandwidth, electromechanical coupling, and quality factor while meeting constraints on device area~\cite{morgan2007,ruppel2017filter,Takai2017HighPerformance}.
In classical sensing and actuation, the device layout must accommodate the sample, fluidic, or mechanical interface~\cite{go2017sawreview,ding2012acoustictweezers}.
Applications in quantum acoustics impose additional requirements on SAW cavity modes, coupling to other quantum elements, and the placement of those elements~\cite{Gustafsson2014PropagatingPhonons,manenti2017qad,iyer2024coherentoptical}.
Meeting these requirements calls for device layouts with fabricable dimensions and integer numbers of electrodes.

Given a SAW resonator layout, forward modeling calculates the complex terminal admittance, the current-to-voltage ratio as a function of frequency.
Established equivalent-circuit and coupling-of-modes (COM) models describe this response for a chosen material stack and electrode geometry~\cite{datta1986,hashimoto2000,plessky2000com}.
Calculations using the finite-element method (FEM) and boundary-element methods resolve the underlying fields, providing a more detailed description and effective coefficients for these reduced models~\cite{ventura2001fembem,chen2021hybridfullwave,li2023comextraction}.
Inverse design reverses this task, starting from a target admittance spectrum and seeking geometries that reproduce it within prescribed tolerances.
Unlike parameter identification, in which parameter sets fitted to the same measurement compete as hypotheses, inverse design treats geometries that meet the same specification as alternatives.
When several geometries meet the specification, the choice among them can serve practical requirements that the specification does not encode, such as the number of electrodes, the active area, and the space reserved for other elements.

Finding suitable geometries by numerical optimization requires repeated response calculations as the layout is varied.
An inverse model learns from spectra together with their generating geometries, which serve as training labels.
It then predicts layouts for new target responses, reducing the search required for each design.
This makes a trained inverse model particularly useful when many resonators must be designed within the same material platform.
Machine learning has already accelerated SAW forward modeling and device optimization~\cite{radojkovic2023ann,hou2024mlsawfilter,ma2025spuriousfree}.
Inverse predictors have estimated COM parameters from response features~\cite{mlforsaw_2024} and device geometry from performance indicators~\cite{tandemnn_2025}, and a physics-guided surrogate library has combined inverse synthesis with measured and simulated resonator data~\cite{liu2026intelligentresonator}.
More broadly, tandem networks resolve conflicting inverse labels through a forward response~\cite{liu2018tandem}.
Multihead and mixture-density networks return several designs for one target spectrum in photonics~\cite{yuan2024multiheaded,unni2020deepmdn}, while probabilistic and generative models represent alternatives through learned distributions in photonics and acoustics~\cite{so2020deep,luo2020probability,ahmed2021acousticcloak}.
Representing several outputs does not by itself determine which geometric coordinates should be fitted to the generating layout and which should remain free for design.
This choice requires knowledge of the physical origin of the alternatives.

We focus here on a typical one-port resonator, which has a central IDT between two Bragg reflectors.
We specify its complete complex admittance over an operating band, thousands of spectral samples for four layout coordinates, as a filter or cavity designer requires.
Substantially different geometries can meet this specification where the physics keeps their responses nearly unchanged.
Two physical effects do so here.
A reflected wave crosses the adjacent IDT--reflector gap twice, so increasing the gap by half its propagation wavelength adds a round-trip phase of $2\pi$ at the chosen reference frequency.
This recurrence produces separated gap branches whose spectra can remain close over a finite frequency band.
The response also becomes weakly dependent on the number of reflector strips as the finite grating approaches its long-reflector limit under the specified propagation losses.
These two effects result in a physically structured nonuniqueness, which we call \emph{inverse-design degeneracy}.
Within a prescribed response tolerance, valid layouts form narrow, separated branches in a multimodal error landscape.
A valid design on another gap branch, or with a shorter saturated reflector, can reproduce the target while differing substantially from the labeled geometry.
Direct regression toward that label, as in conventional inverse models, penalizes such designs even though they meet the specification.

We use these two mechanisms to guide a physics-informed multihead neural network for resonator inverse design.
Physics-informed learning embeds physical knowledge in the training data, the network architecture, or the loss function~\cite{karniadakis2021piml,willard2023integrating}.
Here a calibrated COM model supplies the training responses, while recurrence and saturation determine how the generating labels are used.
A periodic gap loss guides the round-trip phase without selecting a gap branch.
The number of reflector strips is supervised only for short reflectors, leaving longer gratings to response matching.
The recurrence also organizes the outputs into half-wavelength gap intervals, which the network ranks for each target before predicting a complete layout within each selected interval.
The network returns twenty candidate layouts in one evaluation.
Fabrication projection and response verification identify valid designs under a budget on the total number of IDT fingers and reflector strips.
Full-field FEM calculations independently test the underlying phase recurrence.
On 2000 independent targets, the network finds a valid design for $96.7\%$ on average, and usually on several gap branches.
By comparison, a mixture-density network and phase-aware gradient-boosted regression with explicit half-wavelength enumeration reach $69.0\%$ and $36.7\%$.
Learning complete layouts also outperforms enumerating gap shifts of a single prediction.
Replacing the periodic gap loss by absolute gap labels costs about a quarter of the solved targets.
Valid alternatives include shorter reflectors that meet this electrode budget.
Physics-informed learning thus turns inverse-design degeneracy into design freedom in the number of electrodes and the active area.

The paper is organized as follows.
Section~\ref{sec:model} introduces the resonator, the calibrated COM response, and the inverse-design specification.
Section~\ref{sec:degeneracy} analyzes gap-phase recurrence and reflector saturation, including full-field FEM tests.
Section~\ref{sec:method} presents the physics-informed multihead network, its training objective, and design verification.
Section~\ref{sec:results} evaluates the predicted designs, tests the supervision choices, and compares the network with phase enumeration and other inverse methods.
Section~\ref{sec:discussion} discusses the design implications, and Sec.~\ref{sec:conclusion} summarizes the conclusions.

\section{Device, forward response, and inverse specification}
\label{sec:model}

A calibrated COM model maps a resonator layout to its terminal-admittance spectrum.
Inverse design seeks fabricable layouts whose spectra meet a prescribed tolerance around the target.
We describe the device and its forward response in Sec.~\ref{sec:ecom-forward} and define the inverse specification in Sec.~\ref{sec:inverse-coordinates}.

\subsection{Geometry and calibrated COM response}
\label{sec:ecom-forward}

\begin{figure}[t]
 \includegraphics[width=\columnwidth]{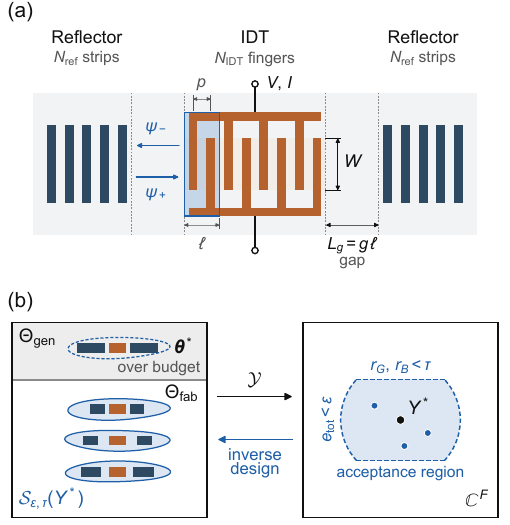}
 \caption{SAW resonator geometry and inverse-design specification.
 (a) A one-port resonator with terminal admittance $Y=I/V$ has a central IDT with $\Nidt$ fingers and aperture $W$ between two reflectors with $\Nref$ floating strips each.
 Adjacent electrode centers are separated by the pitch $p=\ell/2$ in the IDT and in each reflector.
 The shaded IDT period $\ell$ contains two fingers connected to opposite busbars.
 Dashed reference planes bound the COM gap $L_g=g\ell$ between the facing section ends.
 The amplitudes $\psi_+$ and $\psi_-$ describe right- and left-going acoustic waves.
 (b) Inverse design.
 The forward map $\Yop$ sends each geometry in $\Theta_{\mathrm{fab}}\subset\Theta_{\mathrm{gen}}$ to a point of $\mathbb{C}^F$, its admittance spectrum on $F$ frequencies.
 Curved and flat boundaries around the target $Y^*$ mark the total-error bound $\varepsilon$ and component bounds $\tau$, respectively, and filled blue regions form the inverse set $\Seps(Y^*)$ of Eq.~(\ref{eq:inverse-set}).
 Icons show layouts with different gaps and reflector lengths, and blue points mark their responses.
 The gray band is the part of $\Theta_{\mathrm{gen}}$ beyond the electrode budget.
 It contains the generating geometry $\thv^*$, whose response is $Y^*$, together with the dashed region of nearby layouts.
 Both panels are schematic, with fewer electrodes drawn and gaps enlarged.}
\label{fig:device-model}
\end{figure}

We study the resonator cavity, which consists of a central IDT between two finite Bragg reflectors with equal gaps on either side, as schematically shown in Fig.~\ref{fig:device-model}(a).
A voltage applied to the IDT excites counterpropagating surface waves, which cross the gaps, reflect from the reflectors on both sides, and return, so that the cavity field feeds back into the terminal current.
The IDT fingers and the reflector strips share the electrode pitch $p=\ell/2$, i.e., the center-to-center spacing of adjacent electrodes.
Successive IDT fingers connect alternately to the top and bottom busbars, so the transducer repeats with the electrode-pair period $\ell$.
Each reflector strip floats individually, so the grating repeats with period $p$.
A geometry is specified by the design vector
\begin{equation}
 \thv=(\Nidt,\Nref,W,g),
 \label{eq:design-vector}
\end{equation}
where $\Nidt$ is the number of IDT fingers, $\Nref$ is the number of strips in each reflector, $W$ is the finger overlap (aperture), and $g=L_g/\ell$ is the normalized gap.
The IDT consists of complete finger pairs, so $\Nidt$ is even and the transducer contains $\Npair=\Nidt/2$ periods.
We assign each electrode a pitch-long cell centered on it, so every section ends half a pitch beyond its outermost electrode centers.
As shown in Fig.~\ref{fig:device-model}(a), the IDT and reflector sections then have lengths $L_{\mathrm{IDT}}$ and $L_{\mathrm{ref}}$, and the gap $L_g$ separates their facing ends,
\begin{equation}
 L_{\mathrm{IDT}}=\Nidt p,\quad
 L_{\mathrm{ref}}=\Nref p,\quad L_g=g\ell.
 \label{eq:geometry-section-lengths}
\end{equation}
Measured between the centers of their outermost electrodes, the IDT and each reflector instead span $(\Nidt-1)p$ and $(\Nref-1)p$.

The COM model describes each section by an electroacoustic P matrix, which relates the outgoing acoustic amplitudes at its two ports and the current at its electrical port to the incident amplitudes and the voltage~\cite{morgan2007,hashimoto2000,plessky2000com}.
The IDT matrix includes both acoustic reflection and electroacoustic transduction.
Cascading these matrices in the physical sequence (reflector--gap--IDT--gap--reflector) gives the terminal admittance
\begin{equation}
 Y(\omega;\thv)=\frac{I(\omega)}{V(\omega)}=P_{33}^{\mathrm{tot}}(\omega;\thv),
 \qquad \omega=2\pi f.
 \label{eq:cascade-admittance}
\end{equation}
Here $P_{33}^{\mathrm{tot}}$ is the electrical element of the cascaded matrix, $f$ is frequency in hertz, $\omega$ is angular frequency in radians per second, and phasors use peak amplitudes and the time dependence $e^{j\omega t}$ with $j=\sqrt{-1}$.

As an example, we consider a $128^\circ$ YX LiNbO$_3$ substrate with \SI{110}{nm} Al electrodes at metallization ratio $0.5$ and $\ell=\SI{4.4}{\micro\metre}$.
FEM calculations with published material constants~\cite{ogi2002lithium} calibrate the COM coefficients of the IDT, floating-reflector, and bare-gap sections~\cite{sun2022fullcom}.
Static-charge and band-edge eigenfield solutions give the effective velocities, reflection and transduction coefficients, and background capacitance.
Table~\ref{tab:ecom-params} lists these values and the specified propagation losses,
and all model parameters quoted below are taken from this table.
The field extraction is uniform across a transversely periodic repeat, without lateral aperture edges.
Each floating reflector strip is equipotential with zero net charge.
Velocities, coupling coefficients, and background capacitance come from static charge and band-edge eigenfields rather than a fit to a complete-cavity response.
The attenuation is specified separately and held fixed across all geometries.
Finite-mirror transmission remains explicit in the cascade.

The acoustic amplitudes are normalized so that a traveling wave carries average power $|\psi_\pm|^2/2$.
Writing $c_{12}=\bar c/\ell$, $\alpha_1=\bar\alpha/\ell$, $C_1=\bar C/\ell$, and $\gamma=\bar\gamma/\ell$ defines the barred reflection, transduction, capacitance, and attenuation parameters in Table~\ref{tab:ecom-params}.
At another aperture, $\bar\alpha$ scales as $\sqrt{W/W_{\mathrm{ref}}}$ and $\bar C$ as $W/W_{\mathrm{ref}}$, while velocity and acoustic reflection remain unchanged.

\begin{table*}[t]
 \caption{\label{tab:ecom-params}Parameters of the calibrated forward model.
 The fixed electrode-pair period is $\ell=\SI{4.4}{\micro\metre}$ and the reference aperture is $W_{\mathrm{ref}}=\SI{100}{\micro\metre}$.
 Complex phases refer to the complete-cell acoustic reference planes and the peak-phasor convention.
 Velocities, reflection, transduction, and background capacitance are extracted from FEM; attenuation is a separately specified input.
 All velocity and coupling dispersion slopes are zero in this profile.}
 \begin{ruledtabular}
 \begin{tabular}{llll}
 Quantity & IDT & Floating reflector & Bare gap\\
 \hline
 Physical period ($\mu$m) & 4.4 & 2.2 & ---\\
 Phase velocity (m/s) & 3862.37 & 3920.98 & 3973.16\\
 Grating band center (MHz) & 877.811 & 891.132 & ---\\
 Lossless stop band (MHz) & --- & 878.90--903.37 & ---\\
 $|\bar c|$ & 0.00523938 & 0.0862724 & 0\\
 $\arg\bar c$ & $+\pi/2$ & $-\pi/2$ & ---\\
 $|\bar\alpha|$ ($\mathrm S^{1/2}$) & 0.00347254 & 0 & 0\\
 $\arg\bar\alpha$ & $\pi$ & --- & ---\\
 $\bar C$ (pF) & 0.0460556 & 0 & 0\\
 $\bar\gamma$ (amplitude Np per $\ell$) & 0.007 & 0.007 & 0.003\\
 \end{tabular}
 \end{ruledtabular}
\end{table*}

The reference frequency is the IDT band center, $f_0=v_{\mathrm{IDT}}/\ell=\SI{877.81}{MHz}$, where $v_{\mathrm{IDT}}$ is the calibrated IDT phase velocity.
The reflector strips share the IDT pitch but have a higher calibrated velocity, which raises their lossless stop band to 878.90--\SI{903.37}{MHz}, above $f_0$.
The reference frequency thus lies \SI{1.09}{MHz} below the lower band edge, where Bragg reflection and propagation loss together set the amplitude decay length of the reflector derived in Sec.~\ref{sec:branches}.

\subsection{Design domains and inverse set}
\label{sec:inverse-coordinates}

The inverse problem involves two geometry domains, illustrated schematically in Fig.~\ref{fig:device-model}(b).
Target spectra are calculated from layouts in a generating domain, and designs are sought in a smaller fabrication domain.

For $\thv=(\Nidt,\Nref,W,g)$, the generating domain is
\begin{equation}
 \begin{aligned}
 \Theta_{\mathrm{gen}}={}&(2\mathbb{Z}\cap[40,500])
 \times(\mathbb{Z}\cap[20,400])\\
 &{}\times([40,400]\,\si{\micro\metre})\times[0.25,15].
 \end{aligned}
 \label{eq:generating-domain}
\end{equation}
Here, $\mathbb{Z}$ denotes the set of integers.
The set $2\mathbb{Z}\cap[40,500]$ restricts $\Nidt$ to even integers from $40$ to $500$, while $\mathbb{Z}\cap[20,400]$ restricts $\Nref$ to integers from $20$ to $400$.
The gap range covers about 29 of the half-wavelength recurrence intervals derived in Sec.~\ref{sec:halflambda},
and reflector lengths extend from about one-sixth of an amplitude decay length for 20 strips to more than three decay lengths, through the approach to saturation.

Designs are restricted to the fabrication domain, the subset of $\Theta_{\mathrm{gen}}$ on the lithographic grid and within the electrode budget:
\begin{equation}
 \Theta_{\mathrm{fab}}=
 \left\{\thv\in\Theta_{\mathrm{gen}}:
 \begin{aligned}
 &W,L_g\in(\SI{10}{nm})\,\mathbb{Z},\\
 &\Nidt+2\Nref\leq700
 \end{aligned}
 \right\}.
 \label{eq:fabrication-domain}
\end{equation}
Both dimensions are thus integer multiples of \SI{10}{nm}.
The electrode budget limits the device size.
It caps the combined COM length, excluding the gaps, at $L_{\mathrm{IDT}}+2L_{\mathrm{ref}}\leq700\ell/2=\SI{1.54}{mm}$ and removes 49\% of the $(\Nidt,\Nref)$ combinations in $\Theta_{\mathrm{gen}}$.
Inverse design finds layouts in $\Theta_{\mathrm{fab}}$ that reproduce target spectra from $\Theta_{\mathrm{gen}}$,
including targets whose generating layouts exceed the budget.
Such targets can be met only by alternative layouts, for example with reflectors that are shorter but still saturated, a regime analyzed in Sec.~\ref{sec:branches}.

On a grid of $F$ frequencies $f_m$ across the band $[0.96f_0,1.04f_0]$, with $\omega_m=2\pi f_m$, the complex terminal admittance forms the $F$-dimensional vector
\begin{equation}
 \Yop(\thv)=\bigl(Y(\omega_1;\thv),\ldots,Y(\omega_F;\thv)\bigr),
 \label{eq:forward-map}
\end{equation}
which places each geometry at a point in the response space $\mathbb{C}^F$, the space of $F$-dimensional complex vectors.
Let $Y^*\in\mathbb{C}^F$ be the target spectrum.
For the conductance and susceptance components $G=\operatorname{Re}Y$ and $B=\operatorname{Im}Y$, define the total error and the relative component errors
\begin{align}
 \etot&=\frac{\|\Yop(\thv)-Y^*\|_2^2}{\|Y^*\|_2^2},
 \label{eq:observable-error}\\
 r_G&=\frac{\|G-G^*\|_2}{\|G^*\|_2},\qquad
 r_B=\frac{\|B-B^*\|_2}{\|B^*\|_2},
 \label{eq:joint-acceptance}
\end{align}
where $G^*=\operatorname{Re}Y^*$ and $B^*=\operatorname{Im}Y^*$.
The Euclidean norm $\|x\|_2=(\sum_{m=1}^{F}|x_m|^2)^{1/2}$ runs over all frequency samples, so $\etot$ is the normalized mean-square error of the complex admittance.

An admittance specification combines the target spectrum on this frequency band with tolerances on the response errors.
The finite-tolerance inverse set consists of the admissible layouts that meet this specification:
\begin{equation}
 \Seps(Y^*)=\{\thv\in\Theta_{\mathrm{fab}}:\etot<\varepsilon,\ r_G<\tau,\ r_B<\tau\}.
 \label{eq:inverse-set}
\end{equation}
Unless stated otherwise, $\varepsilon=\varepsilon_0=\epsTol$ and $\tau=\tau_0=0.20$.
The three inequalities together define the joint response bounds.
For an equal-amplitude voltage sweep, $I=YV$ gives $\sqrt{\etot}=\|I-I^*\|_2/\|I^*\|_2$, so the total bound corresponds to a relative root-mean-square (RMS) error of $\sqrt{\varepsilon_0}\approx7.1\%$ in the complex terminal current across this band.
The component bounds guard against a poorly matched conductance or susceptance when its target norm is small.

A layout in $\Seps(Y^*)$ is a valid design for the target.
Along a geometric direction with nonzero linear response sensitivity, the total error grows quadratically with a small displacement from the generating layout, giving a local range proportional to $\varepsilon^{1/2}$.
We use \emph{degenerate designs} for valid layouts related by large geometric changes that leave the response nearly unchanged.
Section~\ref{sec:degeneracy} identifies these changes through gap-phase recurrence and reflector saturation.

\section{Physical structure of inverse-design degeneracy}
\label{sec:degeneracy}

\begin{figure*}[t]
 \includegraphics[width=\textwidth]{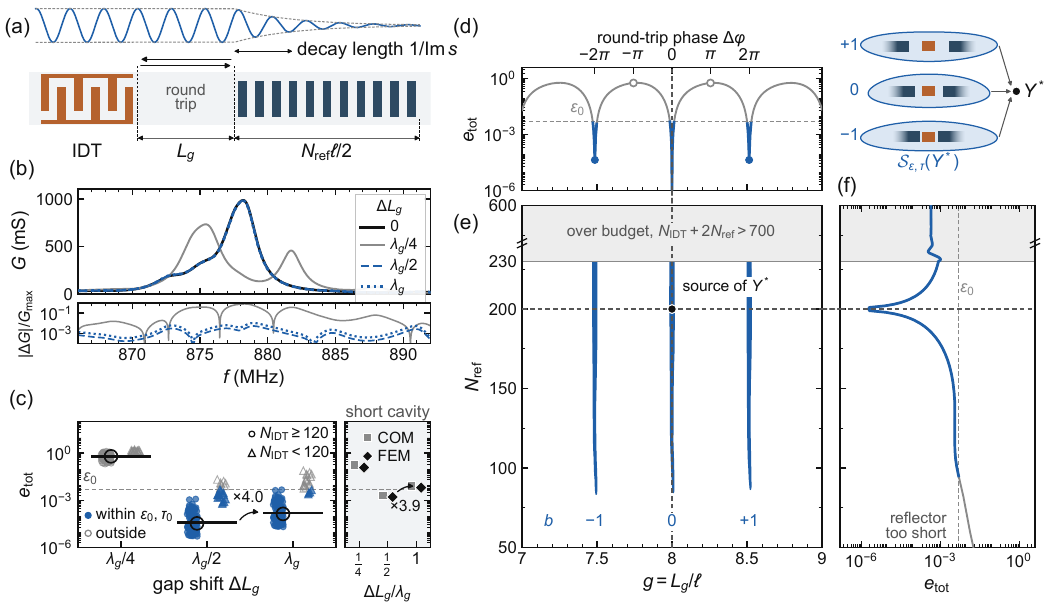}
 \caption{Gap-phase recurrence and reflector saturation organize the inverse set.
 (a) A reflected wave crosses the gap twice and decays inside the reflector over the length $1/\operatorname{Im}s$ given by Eq.~(\ref{eq:reflector-asymptotic}).
 (b) Conductance of one illustrative geometry from (c) under equal shifts $\Delta L_g$ of both gaps, with gap wavelength $\lambda_g=2\Delta L_\pi$.
 The lower strip shows the conductance difference from the unshifted response, normalized by its peak $G_{\max}$.
 (c) Total errors for 128 Latin-hypercube COM geometries on 8000 frequencies.
 Circles denote $\Nidt\geq120$ and triangles $\Nidt<120$; filled blue markers meet the joint response bounds, and open gray markers do not.
 Black bars mark the medians over all 128 geometries; the median full-wavelength error is about four times the half-wavelength error.
 The separate short-cavity panel compares COM (gray squares) and full-field FEM (black diamonds) on 49 frequencies, each relative to its own unshifted response.
 (d)--(f) Total error relative to the source $(\Nidt,\Nref,W,g)=(240,200,\SI{100}{\micro\metre},8)$, marked by the black point in (e).
 Blue in the $(g,\Nref)$ map (e) is the inverse set, labeled by branch index $b$.
 Dashed guides connect the source to the cuts at $\Nref=200$ in (d) and $g=8$ in (f).
 Blue segments of these cuts meet the joint response bounds and gray segments do not; filled and open circles in (d) mark half- and quarter-wavelength shifts.
 The upper axis gives the round-trip phase $\Delta\varphi=2\pi(g-8)/\Delta g_\pi$.
 Gray shading marks $\Nref>230$, beyond the electrode budget; the $\Nref$ axes are compressed above this boundary to show the extended sweep to 600 strips.
 Zero error is drawn at the lower error limit.
 The upper-right schematic shows layouts on three gap branches within the same inverse set $\mathcal{S}_{\varepsilon,\tau}(Y^*)$.}
 \label{fig:landscape}
\end{figure*}

Inverse-design degeneracy arises from two physical mechanisms that keep the admittance nearly unchanged under large changes in geometry.
In a cavity bounded by distributed reflectors, the gaps and reflectors affect the terminal admittance of a given IDT only through the effective reflections returned to it.
Shifting a gap by half a wavelength approximately restores the round-trip phase of this reflection, while changing the number of strips of a nearly saturated reflector barely changes it.
For a linear wave-port description, let $\mathsf S$ be the IDT's acoustic scattering matrix, $\bm p$ its electrical-to-acoustic excitation, $\bm c^T$ its electrical readout, and $Y_{\mathrm I}$ its unloaded admittance.
If $\mathsf R=\operatorname{diag}(\rho_L,\rho_R)$ contains the effective reflections returned through the gaps, eliminating the internal acoustic amplitudes gives
\begin{equation}
 Y=Y_{\mathrm I}+\bm c^T(\mathbb I-\mathsf R\mathsf S)^{-1}\mathsf R\bm p,
 \label{eq:loaded-admittance}
\end{equation}
where $\mathbb I$ is the $2\times2$ identity and $T$ denotes ordinary transpose.
This expression retains acoustic reflection within the IDT.
At fixed IDT geometry, changes in $\mathsf R$ control the admittance change, with amplification by the cavity-feedback inverse.
Figure~\ref{fig:landscape} shows how the half-wavelength shift separates valid layouts into gap branches and how saturation extends each branch over a broad range of reflector lengths.

\subsection{Gap-phase recurrence}
\label{sec:halflambda}
\label{sec:fem-recurrence}

A wave returned by a reflector traverses its adjacent gap twice, as shown in Fig.~\ref{fig:landscape}(a).
At angular frequency $\omega$, the wave number is $k_g(\omega)=\omega/v_g$, where $v_g$ is the SAW phase velocity in the bare gap.
For amplitude attenuation $\gamma_g$ per unit length, the one-way transmission is
\begin{equation}
 t_g(\omega,L_g)=e^{-\gamma_gL_g}e^{-jk_g(\omega)L_g}.
 \label{eq:gap-transmission}
\end{equation}
The reflection that the IDT sees through each gap therefore contains the round-trip factor $t_g^2$~\cite{plessky2000com}.
At the reference frequency $f_0$, the angular frequency is $\omega_0=2\pi f_0$ and the bare-gap wavelength is $\lambda_g=v_g/f_0$.
The round-trip phase recurs after the half-wavelength shift
\begin{equation}
 \Delta L_\pi=\frac{\pi}{k_g(\omega_0)},\qquad
 \Delta g_\pi=\frac{\Delta L_\pi}{\ell}=\frac{v_g}{2f_0\ell}.
 \label{eq:gap-increment}
\end{equation}
With the calibrated bare-gap velocity $v_g=3973.16\,\mathrm{m\,s^{-1}}$, Eq.~(\ref{eq:gap-increment}) gives $\Delta g_\pi=0.51434$, corresponding to the physical shift $\Delta L_\pi=\lambda_g/2\approx\SI{2.263}{\micro\metre}$.
Surface waves propagate faster on the bare substrate than under the metallized IDT, so this shift is slightly longer than the electrode pitch $p$.
The velocity $v_g$ and the reference frequency $f_0$ set the same recurrence increment for every layout in the generating domain.

Under $L_g\mapsto L_g+n\Delta L_\pi$ for integer $n$, the round-trip factor obeys
\begin{equation}
 \frac{t_g^2(\omega,L_g+n\Delta L_\pi)}{t_g^2(\omega,L_g)}
 =e^{-2n\gamma_g\Delta L_\pi}
 e^{-j2n\Delta L_\pi[k_g(\omega)-k_g(\omega_0)]}.
 \label{eq:gap-roundtrip-shift}
\end{equation}
With lossless gaps, and with the IDT and reflector matrices held fixed, this ratio is one at $\omega_0$, so the terminal admittance at $\omega_0$ is unchanged.
This exact recurrence is the acoustic analog of the round-trip phase condition of a Fabry--P\'erot cavity.
Away from $\omega_0$ or with propagation loss, the shift becomes an approximate discrete symmetry of the forward map.
Figure~\ref{fig:landscape}(b) illustrates this for one geometry, in which a quarter-wavelength shift changes the round-trip phase at $f_0$ by $\pi$, whereas half- and full-wavelength shifts restore it.

Across the finite frequency band, Eq.~(\ref{eq:gap-roundtrip-shift}) leaves the phase residual $2n\Delta L_\pi[k_g(\omega)-k_g(\omega_0)]$ and, with propagation loss, the attenuation $2n\gamma_g\Delta L_\pi$, both growing with $|n|$.
When these increments remain small after cavity-feedback amplification, the leading response change is linear in $n$, so the total error grows as $n^2$.
The recurrence positions $g+n\Delta g_\pi$ identify where to seek alternative layouts.
Valid layouts near each position form a gap branch, labeled by $b=n$ relative to the generating gap.
Finite-band response errors and the specified tolerance determine which branches remain available for design.
Figure~\ref{fig:landscape}(c) tests this on 128 Latin-hypercube geometries from the generating domain.
No quarter-wavelength shift meets the joint response bounds, and their median error exceeds $\varepsilon_0$ by two orders of magnitude, so neighboring branches remain well separated.
Within the generating gap range, 116 of 124 half-wavelength shifts and 102 of 119 full-wavelength shifts do, and every failure has a short IDT ($\Nidt<120$).
This is consistent with the wider transduction band of a short IDT, whose response draws more weight from frequencies away from $f_0$, where the recurrence is approximate.
A gap shift alone is therefore least reliable for short IDTs, where learning complete layouts helps most, as the comparisons in Sec.~\ref{sec:headline} show.
The median error for a full-wavelength shift is four times that for a half-wavelength shift, as the $n^2$ growth predicts.
These shifts test the response alone,
whereas membership in the inverse set further requires the fabrication grid and the electrode budget.
In this quadratic regime, the total-error bound gives $|n|\lesssim(\varepsilon/e_1)^{1/2}$, where $e_1$ is the error of a single half-wavelength shift.
When this bound limits acceptance, the valid branch range grows as the square root of the tolerance.
For the source of Fig.~\ref{fig:landscape}(d), the first eleven positive shifts are valid.

Full-field piezoelectric FEM calculations test the recurrence independently of the COM reduction, in the separate short-cavity panel of Fig.~\ref{fig:landscape}(c).
The test cavity is short and lossless, with eight IDT fingers (four pairs) and eight floating reflector strips per side, so that the complete field can be resolved.
Relative to its unshifted response, the half-wavelength shift meets the joint response bounds with a total error about one-third of $\varepsilon_0$.
The quarter-wavelength shift fails them with an error nearly two orders of magnitude larger.
The full-wavelength error is approximately four times the half-wavelength error, as the $n^2$ growth predicts, and exceeds $\varepsilon_0$ in this cavity, whose main resonance lies well above $f_0$.
The FEM spectra use 49 directly solved frequencies across the band and a transversely uniform repeat of width \SI{0.55}{\micro\metre}.
Increasing the axial mesh from 96 to 128 intervals per period changes the base and half-wavelength responses by about $0.4\%$ on their shared check frequencies, without changing the inspected acceptance decisions.
Against the same FEM target, the COM response at the half-wavelength-shifted geometry, with propagation attenuation also set to zero, has $\etot=0.00866$.
The field test therefore supports recurrence while also showing the residual COM-to-FEM response difference for this short cavity.

\subsection{Reflector saturation}
\label{sec:branches}

A reflector saturates when adding strips no longer changes its reflection, because waves returning from its far end have decayed before they reach the cavity.
With propagation loss, and at an operating point outside the stop band, its limiting reflection stays below unity.

For the uniform lossy grating, the reflection coefficient $P_{11}$ approaches its semi-infinite value with the finite-length correction
\begin{equation}
 \begin{aligned}
 P_{11}(L_{\mathrm{ref}})-P_{11}(\infty)&=O(e^{-2\operatorname{Im}(s)L_{\mathrm{ref}}}),\\
 s&=\sqrt{(\delta_{\mathrm r}-j\gamma)^2-|c_{12}|^2},
 \end{aligned}
 \label{eq:reflector-asymptotic}
\end{equation}
on the branch with $\operatorname{Im}(s)>0$, with the reflector length $L_{\mathrm{ref}}=\Nref\ell/2$ between its section ends, as defined in Eq.~(\ref{eq:geometry-section-lengths}).
Here $c_{12}$ is the counterpropagating-wave coupling, $\gamma$ is the amplitude attenuation in the reflector, and $\delta_{\mathrm r}=\omega/v_{\mathrm{ref}}-2\pi/\ell$ is the real wave-number detuning from the Bragg condition, with $v_{\mathrm{ref}}$ the reflector phase velocity;
all three have units of inverse length.
The detuning vanishes at the reflector's Bragg frequency $v_{\mathrm{ref}}/\ell=\SI{891.13}{MHz}$, above $f_0$.
Both Bragg reflection and propagation loss determine the amplitude decay length $1/\operatorname{Im}(s)$~\cite{hashimoto2000,plessky2000com}.
This expression also holds outside the stop band, including the calibrated operating point just below it.
For our calibrated reflector at $f_0$, $1/\operatorname{Im}(s)\approx61\,\ell$, or about 122 strips.

Reflectors spanning several decay lengths are nearly saturated,
whereas a reflector spanning about one decay length still changes its reflection appreciably with each added strip.
Equation~(\ref{eq:loaded-admittance}) carries this exponential convergence over to the terminal response where the decay rate stays positive and the cavity-feedback inverse remains bounded across the band.
For a generating reflector already close to the long-reflector limit, this bound explains why shorter reflectors can meet the same specification.
In the asymptotic regime, reaching a tighter tolerance around the long-reflector response requires only a logarithmic increase in length.
Figure~\ref{fig:landscape}(f) shows directly how the full-band response depends on $\Nref$, including its nonmonotonic approach to the long-reflector limit, as the effect on terminal admittance also depends on cavity feedback.
For this source, every $\Nref$ from 95 through the admissible maximum of 230 meets the joint response bounds.
Together, gap recurrence and reflector saturation shape the inverse set into narrow branches, separated in gap and extended in reflector length, as the map in Fig.~\ref{fig:landscape}(e) shows.

\section{Physics-informed learning of inverse designs}
\label{sec:method}

The previous section identifies degenerate designs through gap recurrence and reflector saturation.
Each training spectrum, however, is labeled with the single geometry that generated it.
Fitting every coordinate to its generating label penalizes other degenerate designs, and single-output squared-error regression can average geometries on different branches into a layout that fails the specification~\cite{bishop1994mdn}.
Multiple outputs allow a model to represent alternative geometries, but they do not decide which coordinates should follow the labels.

We use a multihead network that returns several complete layouts in one deterministic evaluation.
Shared layers, called the trunk, encode the target, and each output head maps this representation to all four geometry coordinates.
We train the network to predict complete degenerate designs for a given target.
The physical structure of inverse-design degeneracy determines which parts of each geometry label the response pins down and which it leaves free.
Gap labels guide the round-trip phase modulo $2\pi$, and reflector labels are used only in the short-reflector regime.
Response matching selects complete layouts that reproduce the target spectrum across the band.

\begin{figure*}[t]
 \includegraphics[width=\textwidth]{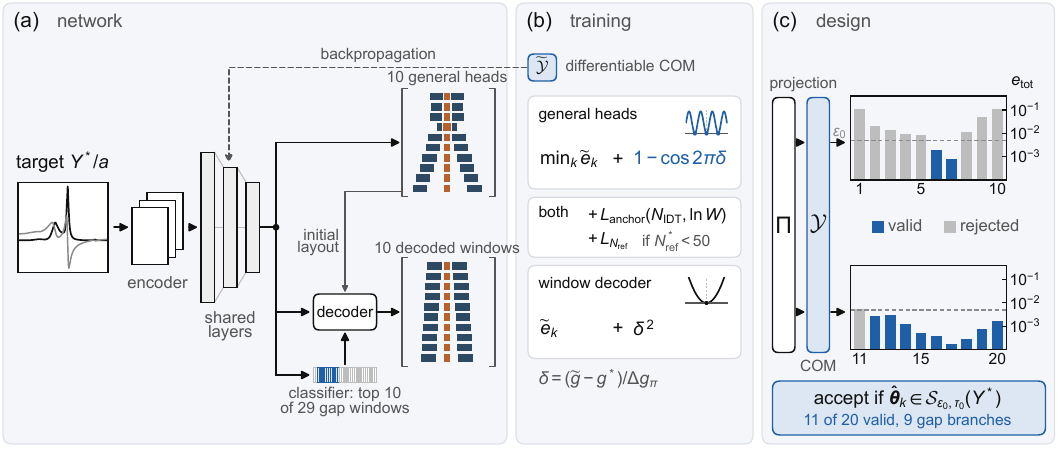}
 \caption{Prediction, physics-informed training, and verification of complete layouts, illustrated with one development target.
 (a) The encoder processes $Y^*/a$, where $a$ is the target's RMS admittance relative to the training reference defined in Sec.~\ref{sec:prediction}; $G^*$ and $B^*$ are black and gray.
 Shared features from the spectrum and descriptors supply ten general heads (upper row) and a classifier with a window-conditioned decoder (lower row).
 Pale-blue cells in the classifier strip mark the ten highest-ranked of 29 gap windows.
 The gray arrow indicates that each selected window takes one assigned general layout as the decoder's starting point.
 Each stack shows its ten layouts in gap order.
 (b) The differentiable COM map $\widetilde{\Yop}$ supplies the training response error $\tilde e_k$.
 General heads are trained with a winner-take-all response loss, in which only the lowest-error head receives the response gradient, and with a periodic gap loss on every head.
 In subsequent decoder training, the layout in the generating gap's window receives the response gradient, with a local gap-label term.
 The normalized gap deviation is $\delta=(\widetilde g-g^*)/\Delta g_\pi$; the corresponding round-trip phase difference at $f_0$ is $2\pi\delta$.
 Both stages use the transduction anchors and the short-reflector label term.
 The dashed backpropagation path illustrates the general stage; the encoder and shared layers are fixed for the decoder stage.
 (c) Projection $\Pi$ gives integer numbers of electrodes and grid-aligned dimensions, and the original COM model verifies the response.
 The two bar panels show total errors for the corresponding rows, with valid candidates in blue and rejected candidates in gray.
 Eleven of the twenty candidates are valid and occupy nine gap branches.
 The two forward maps use the same calibrated COM coefficients.}
 \label{fig:system-pipeline}
\end{figure*}

\subsection{Predicting complete layouts}
\label{sec:prediction}

We now show how one evaluation of the network predicts twenty complete layouts.
As shown schematically in Fig.~\ref{fig:system-pipeline}(a), the network receives the target conductance $G^*=\operatorname{Re}Y^*$ and susceptance $B^*=\operatorname{Im}Y^*$ on 800 frequencies across the band $[0.96f_0,1.04f_0]$.
A spectral encoder processes these samples, and its output is supplemented by seven auxiliary descriptors of the resonance features.
Shared layers produce the representation used by the $K_{\mathrm g}=10$ general heads.
Five general heads map into $g\in[0.25,2]$, and five into equal parts of $[2,15]$.
Before encoding, each target is divided by $a=Y^*_{\mathrm{rms}}/Y_{\mathrm{rms,ref}}$, where $Y^*_{\mathrm{rms}}=[F^{-1}\sum_m|Y^*(\omega_m)|^2]^{1/2}$ and $Y_{\mathrm{rms,ref}}$ is the training median of this RMS admittance magnitude.
The encoder therefore sees the spectral shape at a common amplitude.
The admittance is proportional to $W$, so its training label is divided by the same factor.
Multiplying the predicted aperture by $a$ and clipping it to \SIrange{40}{400}{\micro\metre} restores the physical scale before fabrication projection.
The rescaled training aperture and the physical aperture thus use different bounds.

Gap-phase recurrence identifies separated gap branches, with finite-band deviations from exact recurrence.
Guided by this structure, a second decoder adjusts the complete layout within a selected gap interval, called a window.
The gap range is divided into 29 such windows of width $\Delta g_\pi$ in Eq.~(\ref{eq:gap-increment}), with the last truncated at the domain boundary.
A classifier ranks them from the shared features, trained on the window containing each generating gap.
Each window is assigned one general head, whose layout provides the decoder's starting point.
The decoder adjusts all four coordinates of $\thv=(\Nidt,\Nref,W,g)$ while keeping the gap in that window.
At design time, the decoder is evaluated in the ten highest-ranked windows.
Together with the ten general heads, it doubles the number of design candidates to $K=20$, without a forward calculation or per-target optimization.
After aperture restoration, each candidate $\widetilde\thv_k$, with $k=1,\ldots,20$, is a continuous geometry within the physical coordinate bounds.
Its numbers of IDT fingers and reflector strips, $\widetilde N_{\mathrm{IDT}}$ and $\widetilde N_{\mathrm{ref}}$, vary continuously.
The output map enforces $20\leq\widetilde N_{\mathrm{ref}}\leq350-\widetilde N_{\mathrm{IDT}}/2$, keeping every candidate within the electrode budget by construction.
Integer numbers of electrodes and the lithographic grid are imposed at verification, as described in Sec.~\ref{sec:metrics}.

\subsection{Response matching and geometric supervision}
\label{sec:supervision}

The training objective combines response matching with geometric supervision informed by the physical mechanisms described in Sec.~\ref{sec:degeneracy}.
The response term compares each predicted spectrum with the target.
The label terms anchor the transduction geometry and guide the gap phase without requiring every coordinate to reproduce its generating value.

For target $i$ and general head $k=1,\ldots,K_{\mathrm g}$, the differentiable training response $\widetilde Y$ on $F$ angular frequencies gives the relaxed counterpart of the total error $\etot$,
\begin{equation}
 \widetilde e_{ik}=\frac{\sum_{m=1}^{F}|\widetilde Y(\omega_m;\widetilde\thv_{ik})-Y_i^*(\omega_m)|^2}
 {\sum_{m=1}^{F}|Y_i^*(\omega_m)|^2}.
 \label{eq:head-spec-loss}
\end{equation}
Hard winner-take-all (WTA) training~\cite{guzman2012mcl,lee2016stochastic,rupprecht2017multiplehypotheses} keeps only the lowest-error general head for each target,
giving the response loss $L_{\mathrm{WTA}}=N_b^{-1}\sum_{i=1}^{N_b}\min_k\widetilde e_{ik}$ over a batch of $N_b$ targets.
The response gradient passes through the winning head and shared layers, allowing each head to specialize.
The label terms below act on every general head.

We use the gap label to guide the round-trip phase while leaving the gap branch free.
At $f_0$, the gaps $g_i^*$ and $g_i^*+n\Delta g_\pi$ have the same round-trip phase modulo $2\pi$.
We therefore use a periodic gap loss that gives all these gaps the same penalty, in the cosine form used for angle regression~\cite{beyer2015biternion},
\begin{equation}
 L_\phi=\frac{1}{N_bK_{\mathrm g}}\sum_{i=1}^{N_b}\sum_{k=1}^{K_{\mathrm g}}
 \left[1-\cos\!\left(2\pi\frac{\widetilde g_{ik}-g_i^*}{\Delta g_\pi}\right)\right].
 \label{eq:phase-loss}
\end{equation}
The penalty vanishes whenever $\widetilde g_{ik}=g_i^*+n\Delta g_\pi$, leaving response matching to determine which alternatives fit the finite-band target as shown in Fig.~\ref{fig:system-pipeline}(b).
The period $\Delta g_\pi$ follows from the calibrated bare-gap velocity through Eq.~(\ref{eq:gap-increment}) and is fixed before training.

The number of IDT fingers controls the transduction length and bandwidth, while the aperture scales capacitance and admittance.
Soft anchors penalize deviations of $\Nidt$ and $\ln W$ from their generating labels,
\begin{equation}
 L_{\mathrm{anchor}}=\frac{1}{2N_bK_{\mathrm g}}\sum_{i,k}
 \left(\delta_{N,ik}^2+\delta_{W,ik}^2\right),
 \label{eq:anchor-loss}
\end{equation}
where $\delta_{N,ik}=(\widetilde N_{\mathrm{IDT},ik}-N^*_{\mathrm{IDT},i})/460$ and $\delta_{W,ik}=\ln(\widetilde W_{ik}/W_i^*)/4.770$.
The denominators are the IDT-finger range and the logarithmic span of the rescaled aperture range.
The aperture ratio is unchanged by applying the same amplitude rescaling to the prediction and label.
They guide the transduction geometry while allowing deviations favored by response matching.
We supervise the number of reflector strips only for generating layouts that satisfy the electrode budget and have fewer than 50 strips per side, about 0.4 amplitude decay lengths.
In this short-reflector regime, the label term is
\begin{equation}
 L_{N_{\mathrm{ref}}}=\frac{0.5}{N_bK_{\mathrm g}}\sum_{i,k}m_i
 \left(\frac{\widetilde N_{\mathrm{ref},ik}-N^*_{\mathrm{ref},i}}{380}\right)^2,
 \label{eq:short-reflector-loss}
\end{equation}
where $m_i=1$ for the eligible generating layouts and zero otherwise.
For the remaining targets, response matching determines the reflector length, including the transition toward saturation.

\begin{samepage}
With a fixed response weight $w_{\mathrm{spec}}=0.67081$, chosen before the present fits to balance initial gradient scales, the general-head objective is
\begin{equation}
 L=w_{\mathrm{spec}}L_{\mathrm{WTA}}+L_{\mathrm{anchor}}+L_\phi+L_{N_{\mathrm{ref}}}.
 \label{eq:total-loss}
\end{equation}
\end{samepage}
The window decoder is trained after the general network is fixed.
For each target, only the layout decoded in the window containing the generating gap is trained, with its response error, the same anchors and short-reflector rule, and a squared gap deviation normalized by $\Delta g_\pi$.
Periodic supervision thus trains the general heads across branches, while this local gap term trains the decoder within the generating gap's window.

To differentiate the response with respect to the numbers of IDT fingers and reflector strips, $\widetilde Y$ bilinearly interpolates the complex admittance between the four neighboring layouts with integer numbers of finger pairs and strips.
The interpolated response equals the original COM response at integer values.

\subsection{Design verification and performance metrics}
\label{sec:metrics}

A valid design requires integer numbers of electrodes and dimensions on the fabrication grid.
At design time, each predicted geometry therefore undergoes the fabrication projection $\Pi$ illustrated in Fig.~\ref{fig:system-pipeline}(c),
\begin{equation}
 \widehat N_{\mathrm{IDT}}=2\operatorname{round}(\widetilde N_{\mathrm{IDT}}/2),
 \qquad
 \widehat N_{\mathrm{ref}}=\operatorname{round}(\widetilde N_{\mathrm{ref}}),
 \label{eq:count-projection}
\end{equation}
where $\operatorname{round}(\cdot)$ gives the nearest integer, and $W$ and $L_g$ are snapped to the \SI{10}{nm} grid.
The original COM model recalculates the projected response on 8000 frequencies.
The layout is valid if it lies in $\Theta_{\mathrm{fab}}$ and meets all three response bounds in Eq.~(\ref{eq:inverse-set}).

We assess inverse design by the validity and diversity of the predicted layouts.
A geometry-label error, such as the RMS deviation from the generating geometry, can penalize a valid degenerate design.
For $N$ targets with $K$ projected candidates $\hat\thv_{ik}=\Pi(\widetilde\thv_{ik})$ each, let $v_{ik}=\mathbf{1}\bigl\{\hat\thv_{ik}\in\mathcal S_{\varepsilon_0,\tau_0}(Y_i^*)\bigr\}$ mark the valid candidates,
where $\mathbf{1}\{\cdot\}$ is one when its condition holds and zero otherwise,
and let $N_{\mathrm{br},i}$ be the number of distinct gap branches occupied by the valid candidates for target $i$.
Target success and multiple-branch coverage are then
\begin{equation}
 \begin{aligned}
 p_{\mathrm{succ}}&=\frac1N\sum_{i=1}^{N}\max_k v_{ik},\\
 p_{\mathrm{multi}}&=\frac1N\sum_{i=1}^{N}\mathbf{1}\{N_{\mathrm{br},i}\geq2\}.
 \end{aligned}
 \label{eq:success-metric}
\end{equation}
The first measures how often a method solves a target, and the second how often it offers valid designs on more than one gap branch.
Both use all evaluated targets.
The candidate acceptance rate is the fraction of all candidates that are valid, including repeated outputs.
For offline branch counting, a valid candidate with projected gap $\hat g_{ik}$ has index $b_{ik}=\operatorname{round}\!\left((\hat g_{ik}-g_i^*)/\Delta g_\pi\right)$ relative to the generating gap.
Each occupied index is counted once in $N_{\mathrm{br},i}$.
The generating gap is used only for this statistic, not for prediction or acceptance.

\section{Inverse-design performance and design choices}
\label{sec:results}

We evaluate whether physics-informed learning returns complete degenerate designs for unseen target spectra and how these designs help meet geometric constraints such as the electrode budget and active area.
Unless stated otherwise, reported rates are averaged over three training runs.

\subsection{Degenerate layouts for one target}
\label{sec:example}

\begin{figure}[t]
 \includegraphics[width=\columnwidth]{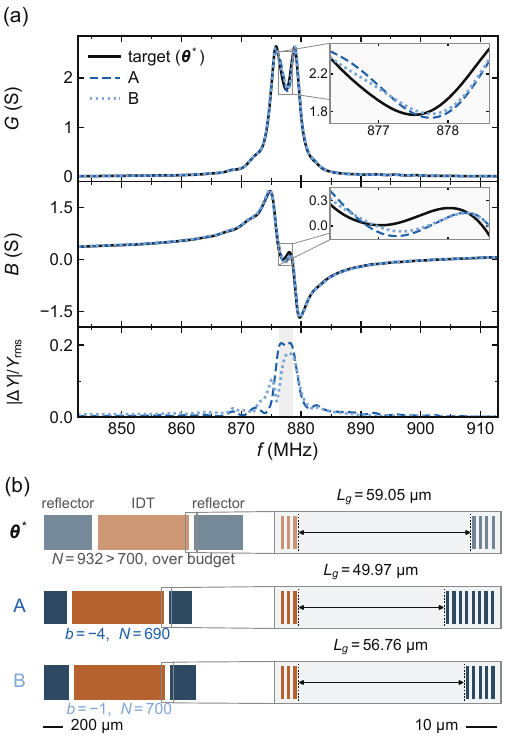}
 \caption{Geometrically distinct layouts satisfying a common admittance specification.
 A development-stage fit returns eleven valid candidates on ten gap branches; A and B have the smallest and largest active areas among them.
 (a) Conductance $G$ and susceptance $B$ of the target (black solid), layout A (dashed), and layout B (dotted), on 8000 frequencies.
 Outlined boxes and connecting lines identify the magnified intervals, 876.3--878.6~MHz.
 The lowest strip gives the pointwise normalized residual $|\Delta Y|/Y_{\mathrm{rms}}$, where $\Delta Y=Y-Y^*$ and $Y_{\mathrm{rms}}=[F^{-1}\sum_m|Y_m^*|^2]^{1/2}$.
 Its gray band marks the same frequency interval.
 (b) Generating layout $\thv^*$, faded because it exceeds the electrode budget, and layouts A and B at a common scale.
 Block length gives COM section length, and block height gives aperture $W$.
 The connected insets magnify the outlined right gaps on a common scale, aligned at the IDT reference plane.
 Dashed lines mark the gap reference planes, arrows give $L_g$, and $N=\Nidt+2\Nref$ is the total number of electrodes.}
 \label{fig:spectral-equivalence}
\end{figure}

Figure~\ref{fig:spectral-equivalence} shows two degenerate layouts that reproduce the same target spectrum.
For this development target, the multihead network returns eleven valid candidates from twenty predictions.
Layouts A and B have the smallest and largest active areas among them.
Their total errors lie below $\varepsilon_0=5\times10^{-3}$, with conductance and susceptance errors below $5\%$.
The lowest strip of Fig.~\ref{fig:spectral-equivalence}(a) shows that the largest pointwise residual occurs between the two conductance peaks.
Figure~\ref{fig:spectral-equivalence}(b) draws the generating layout and layouts A and B to a common scale.
Layout A lies on gap branch $b=-4$ and layout B on $b=-1$, and they also differ in reflector length and aperture.
The generating layout exceeds the electrode budget, whereas A and B, with shorter reflectors, meet it.
Section~\ref{sec:count-freedom} returns to this saving.

\subsection{Target success on the independent test set}
\label{sec:headline}

All learned models use the same 47\,993 training layouts, including 24\,000 short-IDT layouts.
Training apertures are drawn uniformly over \SIrange{40}{400}{\micro\metre} by the linear admittance scaling before input normalization.
A separate 512-target development set determines the network's training budget.
The test set contains 2000 targets drawn once, after every model and evaluation rule compared here was fixed.
It consists of eight strata of 250 targets combining short or long IDTs ($\Nidt<120$ or $\geq120$), few or many reflector strips per side ($\Nref<50$ or $\geq50$), and small or larger gaps ($g<2$ or $\geq2$).
Table~\ref{tab:headline} shows that the multihead network finds a valid design for $96.7\%$ of these targets.
For $93.8\%$, it provides valid designs on at least two gap branches.
A solved target receives on average 11 valid candidates on 8 distinct branches.

\begin{table}[t]
 \caption{\label{tab:headline}Comparison of the multihead network with a mixture-density network (MDN) and Phase XGBoost.
 Target success and multiple-branch coverage on 2000 independent targets, with twenty candidates per target.
 Short and long IDTs contain 1000 targets each ($\Nidt<120$ and $\geq120$).
 Entries are percentages of all targets in the column, with means and sample standard deviations over three training runs.
 Every candidate undergoes the same fabrication projection and 8000-frequency verification.}
 \begin{ruledtabular}
 \begin{tabular}{lcccc}
 & \multicolumn{3}{c}{Target success} & Multiple\\
 Method & All & Short & Long & branches\\
 \hline
 Multihead network & $96.7{\pm}0.2$ & $94.4{\pm}0.2$ & $99.0{\pm}0.2$ & $93.8{\pm}0.7$\\
 MDN samples & $69.0{\pm}5.2$ & $59.5{\pm}6.6$ & $78.5{\pm}4.0$ & $6.2{\pm}3.1$\\
 MDN means & $40.8{\pm}2.8$ & $26.8{\pm}3.7$ & $54.7{\pm}2.1$ & $9.2{\pm}3.7$\\
 Phase XGBoost & $36.7{\pm}0.8$ & $21.7{\pm}0.6$ & $51.6{\pm}1.0$ & $31.4{\pm}0.7$\\
 \end{tabular}
 \end{ruledtabular}
\end{table}

Table~\ref{tab:headline} also compares the multihead network with two other inverse models trained on the same spectra and labels, one representing multiple outputs and the other using the known phase recurrence explicitly.
For multiple outputs, a mixture-density network (MDN)~\cite{bishop1994mdn} predicts a conditional probability distribution of geometries rather than a single point estimate.
Our MDN uses the same encoder as the multihead network and fits the distribution of generating labels with twenty diagonal-Gaussian components,
and its candidates are either the component means ordered by weight, or twenty random samples.
Phase XGBoost uses gradient-boosted trees~\cite{chen2016xgboost} to regress the numbers of IDT fingers and reflector strips, the aperture, and the round-trip gap phase, and then enumerates half-wavelength gap shifts of its prediction.
It tests whether phase prediction followed by enumeration can replace learning complete degenerate layouts.
Both comparison models use the same 800-point inputs and descriptors as the multihead network.
Their checkpoints are selected on a separate set of 4000 validation layouts, using conditional log likelihood for the MDN and regression error for Phase XGBoost.
Each is trained until its own validation objective stops improving, and none reaches its training cap.
Neither uses a forward calculation or the generating geometry to form its twenty candidates.
Before fabrication projection, both comparison models' outputs are clipped to the coordinate bounds and mapped to the electrode budget by $N_{\mathrm{ref}}\leftarrow\min(N_{\mathrm{ref}},350-N_{\mathrm{IDT}}/2)$.

The multihead network leads the strongest comparison, sampled MDN candidates, by about 28 percentage points in target success.
The advantage is largest for short IDTs, where the multihead network solves $94.4\%$ of the targets and the comparison models at most $59.5\%$.
Phase enumeration varies only the gap, but for these compact devices a half-wavelength gap shift with all other coordinates fixed less often preserves the response, as Fig.~\ref{fig:landscape}(c) shows.
The network controls in Sec.~\ref{sec:supervision-results} test the benefit of learning the complete layouts jointly.

\subsection{What the network learns from the physics}
\label{sec:supervision-results}

The phase recurrence can be used after prediction to enumerate gap shifts, or during learning to guide complete layouts.
Table~\ref{tab:dev-controls} compares these uses of physical knowledge.
These comparisons use the same training pool, half the final epoch budget, and a separate stratified set of 2000 development targets.
The single-head baseline uses the same encoder and general-head objective, with one head spanning the entire gap range.
Its phase-enumerated candidates keep the other three coordinates fixed.

\begin{table}[t]
 \caption{\label{tab:dev-controls}Comparisons of candidate generation and gap supervision on 2000 stratified development targets.
 Entries are target-success percentages with means and sample standard deviations over three training runs.
 Short and long IDTs are split as in Table~\ref{tab:headline}.
 The upper rows change how candidates are formed; the lower rows change gap supervision in the full network.}
 \begin{ruledtabular}
 \begin{tabular}{lccc}
 Model & All & Short & Long\\
 \hline
 Single head (1 candidate) & $44.7{\pm}0.6$ & $14.9{\pm}0.4$ & $74.4{\pm}0.9$\\
 Single head + 20 shifts & $53.4{\pm}0.6$ & $20.6{\pm}0.8$ & $86.3{\pm}0.8$\\
 Rigid gap windows & $92.6{\pm}0.6$ & $87.6{\pm}1.0$ & $97.6{\pm}0.5$\\
 Full network & $95.0{\pm}0.2$ & $91.8{\pm}0.5$ & $98.3{\pm}0.5$\\
 \hline
 No gap loss & $89.1{\pm}1.2$ & $81.4{\pm}2.4$ & $96.8{\pm}1.1$\\
 Absolute gap label & $71.4{\pm}3.8$ & $59.6{\pm}4.1$ & $83.2{\pm}3.6$\\
 \end{tabular}
 \end{ruledtabular}
\end{table}

A single-head network solves about $45\%$ of the development targets.
Enumerating twenty gap-shifted candidates raises success to about $53\%$, but solves only about one-fifth of the short-IDT targets.
The multihead network, which learns complete layouts, raises success to $95.0\%$.
The window decoder also improves on ten general heads with ten rigid window candidates, which shift a general layout into each selected window by an exact multiple of $\Delta g_\pi$.
Predicting all four coordinates within each window adds 2.4 percentage points in target success (95\% confidence interval 1.9--3.0).
The interval is obtained by a stratified paired bootstrap over targets, conditional on the three fixed training runs.
The gain concentrates where the recurrence is least exact.
For short IDTs, target success rises by 4.2 points, and 18 points more of these targets receive valid designs on several branches.
Jointly predicting the four coordinates improves finite-band agreement beyond what a rigid gap shift provides.

Gap supervision also changes target success within the same architecture.
Removing the gap penalties from both training stages lowers success to about $89\%$.
Replacing the periodic gap loss of the general heads by an absolute gap label lowers it to about $71\%$.
The absolute-gap term is scaled to match the initial shared-parameter gradient norm of the periodic loss, with the decoder's local gap term unchanged.
These gap-loss comparisons retain the same general-head gap supports.
The losses are again largest for short IDTs.
An absolute label penalizes phase-equivalent alternatives.
Periodic supervision instead guides every general head toward the target's round-trip phase while preserving access to degenerate designs.

\subsection{Electrode budget and active-area selection}
\label{sec:count-freedom}

\begin{figure}[t]
 \includegraphics[width=\columnwidth]{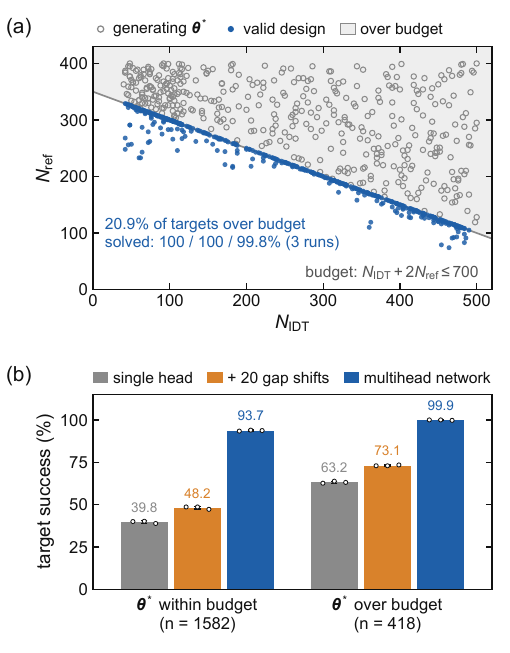}
 \caption{Valid alternatives under the electrode budget.
 (a) Open gray circles show the 418 generating layouts above the budget in the development set; blue filled circles show their valid candidates from the seed-43 network.
 The shaded region exceeds $\Nidt+2\Nref=700$.
 (b) Target success for generating layouts within or above the budget, comparing the single-head network, twenty phase-enumerated candidates from that network (+ 20 gap shifts), and twenty candidates from the multihead network.
 Bars and error bars give means and sample standard deviations over three training runs; open dots show the individual runs.
 Every candidate undergoes fabrication projection and 8000-frequency verification.}
 \label{fig:count-budget}
\end{figure}

Gap recurrence permits different cavity lengths, while reflector saturation allows fewer reflector strips.
For targets whose generating layouts exceed the electrode budget $\Nidt+2\Nref\leq700$, a valid design must differ from the label.
The development set contains 418 such targets, and the multihead network solves all of them in two of the three training runs.
Figure~\ref{fig:count-budget}(a) shows that its valid designs save electrodes primarily by shortening the reflectors.
Figure~\ref{fig:count-budget}(b) separates target success by whether the generating layout meets the budget.
Every generating layout above the budget has more than 100 strips per side, and all three models solve these targets more often than those within the budget.
The multihead network solves essentially all of them, compared with about $63\%$ for the single-head network and $73\%$ after twenty gap shifts.
Within the budget, the three rates are about $40\%$, $48\%$, and $94\%$.
Compared with the given resonator in Fig.~\ref{fig:spectral-equivalence}, layout A uses reflectors about half as long.
It reduces the total number of electrodes from 932 to 690 while meeting the same response bounds.

The valid layouts can also be selected for active area $WL_{\mathrm{act}}$, where $L_{\mathrm{act}}=\ell(\Nidt/2+\Nref+2g)$ spans the outer reflector reference planes and includes both gaps.
On the independent test set, we compare the smallest-area and lowest-error valid candidates for every solved target.
The median area reduction is about $5\%$ in each training run, including solved targets with zero reduction.
This active area excludes busbars, routing, and die margins.
This geometric choice is available without an area objective in training.

\subsection{Computational cost and refinement}
\label{sec:external-comparison}

The network's training cost is paid once and shared across targets, whereas an iterative optimizer such as Adam repeats its search for each target.
Each network is trained for 450 epochs on one NVIDIA RTX 4090, with a 150-epoch general stage followed by 300 epochs of decoder training while the general network is frozen.
The fits use Adam with batches of 64 and an exponential moving average of the weights.
At design time, a development fit generates twenty candidates from a target spectrum, including descriptor extraction and fabrication projection, in a median \SI{1.1}{ms} on one Apple M2 Pro CPU thread.
No forward-model evaluation is needed before verification.

\begin{figure}[t]
 \includegraphics[width=\columnwidth]{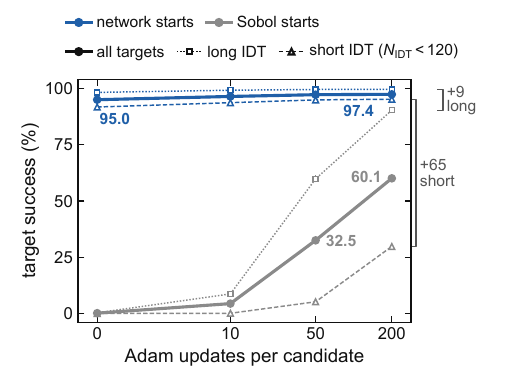}
 \caption{Refinement from network and Sobol starting points.
 Twenty candidates per development target are refined with Adam, starting from network predictions (blue) or Sobol points (gray).
 Curves give mean target success over three training runs for all targets (solid circles), long IDTs (dotted squares), and short IDTs (dashed triangles).
 Short and long IDTs contain 1000 targets each, split at $\Nidt=120$.
 All candidates undergo fabrication projection and 8000-frequency verification at each displayed update budget.
 Brackets mark the network's advantage in percentage points after 200 updates per candidate.
 Zero updates gives the predictions or initial points without refinement.}
 \label{fig:external-comparison}
\end{figure}

Network candidates also serve as starting points for gradient-based refinement, compared with Sobol starting points in Fig.~\ref{fig:external-comparison}.
On the development set, Adam refinement of the twenty network candidates raises target success from $95.0\%$ to $97.3\%$ after 50 updates per candidate and $97.4\%$ after 200.
The same refinement from twenty Sobol starting points reaches $32.5\%$ and $60.1\%$, respectively.
At 200 updates, the network starts still lead by 65 points for short IDTs and 9 points for long IDTs.
The network therefore returns valid alternatives without search and supplies better starting points when a short search is affordable.
Both refinements minimize the interpolated 800-point total error with learning rate 0.03, retain the best iterate, and undergo the same fabrication projection and 8000-frequency verification.

\section{Discussion}
\label{sec:discussion}

The results show how the physical structure of inverse-design degeneracy can guide geometric supervision.
Multiple output heads allow a network to return alternative layouts, and physics-informed supervision determines which alternatives it learns.
It retains phase and transduction information from the label while leaving the gap branch and, for saturated reflectors, the number of strips free to meet the design constraints.
The same physical knowledge could guide supervision in mixture-density or generative models.

These mechanisms also estimate how far the geometry can change at a given tolerance.
The round-trip phase sets the spacing of the gap branches, and the reflector decay length sets the scale over which strips can be removed.
Phase mismatch across the band and attenuation make successive gap shifts accumulate response error.
The leading $n^2$ growth observed in COM and full-field FEM gives a branch range proportional to $\varepsilon^{1/2}$, as derived in Sec.~\ref{sec:halflambda}.
Reflector saturation gives a logarithmic dependence of the required length on $\varepsilon$ in the long-reflector limit.
These scalings describe the extent of the alternatives without enumerating the inverse set.

An existing resonator can be redesigned by using its admittance spectrum as the target and selecting a predicted layout with fewer electrodes or smaller active area.
Additional requirements may concern the acoustic field and its overlap with other elements, as in SAW coupling to qubits or optical fields~\cite{manenti2017qad,iyer2024coherentoptical}.
Spatial imaging has resolved overlapping transverse modes that are not distinguished by the electrical spectrum~\cite{fisicaro2025imaging}.
The predicted layouts can serve as starting points for further field calculations when such spatial requirements matter.

The distinction between identification and design extends to other wave cavities.
When layout parameters are inferred from a measured spectrum, recurrence makes the gap ambiguous between branches, while saturation leaves the reflector length weakly constrained, as in insensitive directions of nonlinear parameter fitting~\cite{transtrum2011geometry}.
In inverse design, these ambiguities instead offer a choice of layouts.
Round-trip phase recurrence and finite-mirror saturation also occur in optical and microwave cavities bounded by distributed reflectors.
Their physical scales can likewise guide which geometric labels to fit and which coordinates to leave to response matching.

\section{Conclusion}
\label{sec:conclusion}

We propose a physics-informed multihead network for the inverse design of surface acoustic wave resonators.
Gap-phase recurrence and saturation of the reflectors give inverse-design degeneracy a physical structure in SAW resonators.
We use these mechanisms to decide which geometric labels guide learning.
Periodic supervision retains gap-phase information, while leaving the number of strips free in saturated reflectors enables shorter gratings under the electrode budget.
The network can return twenty candidate layouts in one evaluation.
On 2000 independent COM targets, mean success over three training runs is $96.7\%$, compared with $69.0\%$ for a mixture-density network and $36.7\%$ for phase-aware regression with explicit half-wavelength enumeration at the same candidate budget.
The advantage of the multihead network is largest for short IDTs, where a gap shift alone least often preserves the response.
Using a given resonator's spectrum as the target lets the designer select alternative layouts with fewer electrodes or smaller active area while meeting the same response bounds.
What limits identification enables freedom to design.
Our method can also be extended to the design of irregularly shaped SAW resonators and hybrid systems coupling a SAW resonator to a superconducting qubit.

\begin{acknowledgments}
This work was supported by the National Natural Science Foundation of China
under Grants No.~92365209 and No.~12374483.
\end{acknowledgments}

\section*{Data availability}
The numerical data and code supporting this study are available from the
corresponding author upon reasonable request.

\bibliography{refs}
\end{document}